\pdfoutput=1
\documentclass[conference]{IEEEtran}
\newcommand{\proj}{Axilicon}
\newcommand{\engine}{Lean Chip Engine}

\usepackage[utf8]{inputenc}
\usepackage[T1]{fontenc}
\usepackage{cite}
\usepackage{amsmath,amssymb}
\usepackage{booktabs,tabularx,array}
\usepackage{xcolor}
\usepackage{listings}
\usepackage[siunitx]{circuitikz}
\usetikzlibrary{arrows.meta,positioning,backgrounds,fit,calc,decorations.pathreplacing,shapes.geometric,shapes.arrows}
\usepackage{tikz-timing}
\usepackage{fontawesome5}
\pdfmapfile{+fontawesome5.map}   %
\usepackage{url}
\usepackage{xurl}
\usepackage[hidelinks]{hyperref}
\definecolor{axFlowF}{RGB}{255,243,224} \definecolor{axFlowD}{RGB}{205,112,26}   %
\definecolor{axEngF}{RGB}{241,233,251}  \definecolor{axEngD}{RGB}{116,66,168}   %
\definecolor{axModF}{RGB}{228,239,252}  \definecolor{axModD}{RGB}{38,98,176}    %
\definecolor{axPrfF}{RGB}{229,245,227}  \definecolor{axPrfD}{RGB}{52,135,58}    %
\definecolor{axBadF}{RGB}{253,235,233}  \definecolor{axBadD}{RGB}{188,58,48}    %
\definecolor{axNeuF}{RGB}{245,245,247}  \definecolor{axNeuD}{RGB}{105,105,115}  %
\definecolor{axCaF}{RGB}{253,232,208}   \definecolor{axCaD}{RGB}{150,84,10}      %
\definecolor{axCbF}{RGB}{220,232,250}   \definecolor{axCbD}{RGB}{24,52,140}     %
\definecolor{axHotF}{RGB}{255,226,130}  \definecolor{axHotD}{RGB}{150,98,0}     %

\definecolor{axKerF}{RGB}{255,248,212} \definecolor{axKerD}{RGB}{176,136,10}   %

\newcommand{\axs}{\rmfamily\fontsize{7.6}{8.9}\selectfont}
\newcommand{\axn}{\rmfamily\fontsize{8.6}{9.8}\selectfont}
\newcommand{\axb}{\rmfamily\bfseries\fontsize{8.8}{10}\selectfont}
\newcommand{\axok}{\textcolor{axPrfD}{\faCheckCircle}}
\newcommand{\axno}{\textcolor{axBadD}{\faTimesCircle}}
\newcommand{\axwarn}{\textcolor{axBadD}{\faExclamationTriangle}}
\newcommand{\axcode}{\tikz[baseline=0.12em, x=1.05em, y=1.05em, line width=0.45pt, sharp corners, axFlowD]{%
  \draw[fill=white, line join=round] (0,0) -- (0,1) -- (0.55,1) -- (0.78,0.77) -- (0.78,0) -- cycle;
  \draw[line join=round] (0.55,1) -- (0.55,0.77) -- (0.78,0.77);
  \draw[line width=0.8pt, line cap=round] (0.13,0.62) -- (0.40,0.62) (0.25,0.45) -- (0.62,0.45)
    (0.25,0.28) -- (0.52,0.28) (0.13,0.11) -- (0.30,0.11);}}

\tikzset{
  axpic/.style={x=1cm, y=1cm, font=\axs, line width=0.6pt, line join=round},
  axpanel/.style={rounded corners=5pt, line width=0.9pt},
  axbox/.style={draw, rounded corners=3pt, align=center, font=\axn, inner sep=2pt, line width=0.8pt},
  axflow/.style={axbox, draw=axFlowD, fill=axFlowF},
  axmodel/.style={axbox, draw=axModD, fill=axModF},
  axspec/.style={axbox, draw=black!75, fill=white},
  axengine/.style={axbox, draw=axEngD, fill=axEngF},
  axtag/.style={draw=axNeuD, fill=white, rounded corners=1.5pt, align=center, font=\axs, inner sep=2pt, line width=0.5pt},
  axarr/.style={-{Stealth[length=1.7mm,width=1.5mm]}, line width=0.8pt},
  axcard/.style={axbox, fill=white, font=\axs},
  axbig/.style={-{Triangle[length=2.2mm,width=3.4mm]}, line width=2pt},
  axgo/.style={-{Triangle[length=1.8mm,width=2.7mm]}, line width=1.4pt},
  axbadge/.style={circle, text=white, font=\rmfamily\bfseries\fontsize{8}{8}\selectfont, inner sep=0pt, minimum size=4.1mm},
  axproof/.style={-{Stealth[length=2.2mm,width=2.2mm]}, line width=1.7pt, axPrfD},
  axlab/.style={font=\axs, inner sep=1pt, align=center},
  axplab/.style={font=\axb, text=axPrfD, inner sep=1pt},
  pics/axff/.style args={#1/#2/#3}{code={
    \draw[draw=#2, fill=white, line width=0.7pt] (-0.42,-0.48) rectangle (0.42,0.48);
    \draw[#2, line width=0.6pt] (-0.42,-0.38) -- (-0.26,-0.26) -- (-0.42,-0.14);
    \node[font=\axn, inner sep=0pt] at (0.03,0.16) {#1};
    \coordinate (-d) at (-0.42,0.16); \coordinate (-q) at (0.42,0.16); \coordinate (-c) at (-0.42,-0.26);}},
}

\definecolor{kw}{RGB}{0,60,140}
\definecolor{cm}{RGB}{0,110,50}
\definecolor{bg}{RGB}{247,247,250}
\lstdefinelanguage{Lean}{
  morekeywords={def,theorem,by,let,import,simp,only,bv_decide,BitVec},
  morecomment=[l]{--}, sensitive=true}
\begin{document}

\title{\raisebox{-0.42em}{\includegraphics[height=1.75em]{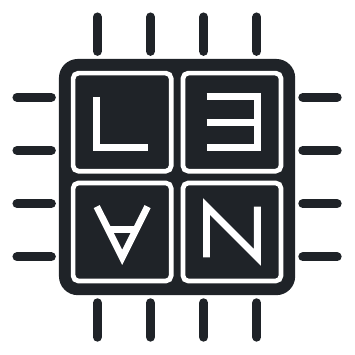}}\hspace{0.35em}\proj: Lean 4 Framework for Multi-Level Hardware Verification}

\author{\IEEEauthorblockN{Bhuvanesh S Kayarabettu}
\IEEEauthorblockA{\textit{University of Wisconsin--Madison}\\
Madison, WI, USA\\
kayarabettu@wisc.edu}}

\maketitle

\begin{abstract}
Verification asks whether a chip does what its documentation says. The usual
answer comes from simulation, often with a testbench built in the Universal
Verification Methodology (UVM), and it covers only the runs the testbench
tried. A proof covers every run. Proving the whole path, from specification to
routed netlist, would let a future digital block be signed off for function
without UVM. \proj{} is a step toward that future, and it introduces Lean~4 to
hardware engineers. Lean is both a programming language and a proof assistant,
so the design, its specification and the proof share one language, and a small
kernel checks the result. \proj{} translates the RTL, the synthesized gates and
the routed netlist of an open-source flow into Lean models in which a register
that reads across clocks may capture any mixture of old and new bits. The
engineer states what the design must do and proves it for the RTL. Two
generated proofs then show that neither synthesis nor place and route adds
behavior the level above does not allow. All three proofs hold for three
open-source chips on the sky130 library: an asynchronous FIFO, a small matrix
multiplier, and an AXI4-Lite crossbar with 2,244 flip-flops, which is checked
against three basic properties.
\end{abstract}


\section{Introduction}

Two blocks on a chip often run on unrelated clocks. When one has data for the
other, the usual go-between is an asynchronous FIFO, a small memory written on
the first clock and read on the second. Its documentation makes a promise that
fits on one line. No word is lost, repeated or delivered out of order.

To know whether a word is waiting, the reading side needs the write pointer, a
counter that lives on the other clock, and a read edge can arrive just as that
counter moves from 7 to 8. In four-bit binary the step from 0111 to 1000 flips
every bit. A read that catches some bits before the flip and some after can
see any number from 0 to 15, and a FIFO that acts on the wrong value hands out
a word nobody wrote.

Such a mistake cannot be patched in silicon. The fix is a respin, which costs
months and, at advanced nodes, millions of dollars~\cite{foster2025}, and only
14~percent of the IC and ASIC projects in the 2024 Wilson study reached
first-silicon success~\cite{wrg2024}.

\begin{figure*}[t]
\centering
\resizebox{0.97\textwidth}{!}{\begin{tikzpicture}[axpic]
  \begin{scope}[every node/.style={axbox, line width=1pt, minimum width=3.0cm, minimum height=0.86cm}]
    \node[draw=axPrfD, fill=axPrfF] (s) at (1.5,3.36) {\textcolor{axPrfD}{\faIcon{file-alt}}\ \textbf{Specification}\\[-1pt]\axs prose document};
    \node[draw=axFlowD, fill=axFlowF] (r) at (6.6,3.36) {\axcode\ \textbf{RTL}\\[-1pt]\axs Verilog};
    \node[draw=axFlowD, fill=axFlowF] (g) at (13.55,3.36) {\textcolor{axFlowD}{\faMicrochip}\ \textbf{Gate netlist}\\[-1pt]\axs standard cells};
    \node[draw=axFlowD, fill=axFlowF] (p) at (17.75,3.36) {\textcolor{axFlowD}{\faProjectDiagram}\ \textbf{Routed netlist}\\[-1pt]\axs buffers, clock tree};
  \end{scope}
  \draw[axbig, black!45] (s) -- node[axlab, text=black, above=3pt] {people write} (r);
  \draw[axbig, black!45] (r) -- node[axlab, text=black, above=3pt] {synthesis} (g);
  \draw[axbig, black!45] (g) -- node[axlab, text=black, above=3pt] {routing} (p);
  \draw[axpanel, axBadD!55, fill=axBadF] (0,0.93) rectangle (11.45,2.74) (11.85,0.93) rectangle (15.4,2.74) (15.7,0.93) rectangle (19.25,2.74);
  \begin{scope}[every node/.style={axcard, draw=axBadD!60, align=left, text width=3.3cm, minimum height=1.52cm, inner sep=2.5pt}]
    \node at (1.95,1.835) {\textbf{\faVial\ Simulation}\\runs the tests people chose\\\axok\ PASS\\\axwarn\ \textcolor{axBadD}{covers only those tests}};
    \node at (5.725,1.835) {\textbf{\faSearch\ Property checking}\\searches all inputs\\\axok\ PASS\\\axwarn\ \textcolor{axBadD}{RTL only, clean crossings}};
    \node at (9.5,1.835) {\textbf{\faRandom\ Clock-crossing check}\\looks for known shapes\\\axok\ PASS\\\axwarn\ \textcolor{axBadD}{the rest is human review}};
    \node[text width=3.15cm] at (13.625,1.835) {\textbf{\faBalanceScale\ Equivalence}\\RTL against gates\\\axok\ PASS\\\axwarn\ \textcolor{axBadD}{says nothing of words}};
    \node[text width=3.15cm] at (17.475,1.835) {\textbf{\faBalanceScale\ Equivalence}\\gates against routed\\\axok\ PASS\\\axwarn\ \textcolor{axBadD}{says nothing of words}};
  \end{scope}
  \draw[axBadD, densely dashed, line width=1pt] (11.65,0.85) -- (11.65,2.80);
  \node[fill=white, inner sep=0.4pt, font=\fontsize{11}{11}\selectfont] at (11.65,1.835) {\axno};
  \foreach \x in {5.725,13.625,17.475} \draw[-{Stealth[length=1.7mm]}, line width=0.9pt, axBadD!75] (\x,0.93) -- (\x,0.56);
  \node[axbox, draw=axBadD, fill=axBadF, line width=1pt, minimum width=19.25cm, minimum height=0.54cm] at (9.625,0.27)
    {\textcolor{axBadD}{\faClipboardList}\ \textbf{Today:} separate PASS marks, and no one statement that ties the routed netlist to the specification \axno};
\end{tikzpicture}}
\caption{The FIFO's four forms today. Each check passes (green) within its
limit (red), and nothing joins the results across the dashed line.}
\label{fig:gap}
\end{figure*}
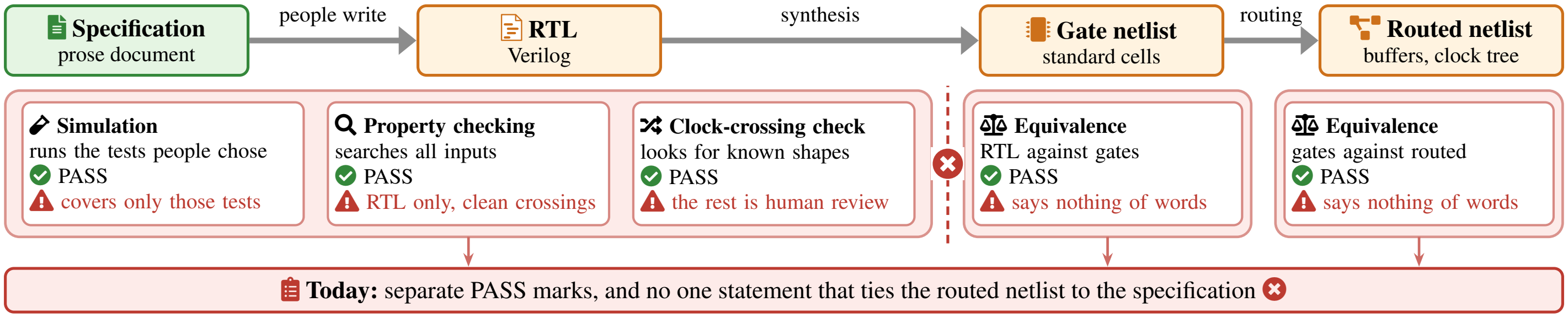

The FIFO is therefore checked many times on its way to the fab, while its form
keeps changing. A sentence in a document becomes Verilog at the register
transfer level (RTL), then a netlist of gates, then a routed netlist full of
buffers and clock wiring that no designer wrote. Each tool looks at one or two
of these forms and prints PASS (Fig.~\ref{fig:gap}), yet when all have passed,
nothing has proved that the routed netlist keeps the promise.

\proj{} addresses that gap with Lean~4~\cite{lean4}. Lean is a programming
language and a proof assistant: one file can hold a program, a theorem about
that program and a proof, which a small checker called the kernel accepts or
rejects. The FIFO's promise becomes a specification in Lean. One proof shows
that the RTL meets it, two more show that neither synthesis nor place and
route adds any behavior the level above does not allow, and a short argument
on paper joins the three. The same steps work for a crossbar with 2,244
flip-flops and for a small matrix multiplier (TPU). The contribution is the
combination: one logic holds the specification, the clock crossing and both
netlists.

\section{Where today's checks stop}

The FIFO in this paper comes from the open-source wb2axip
collection~\cite{wb2axip} and has a memory of eight 16-bit words. Simulation
usually comes first: a testbench, often in the Universal Verification
Methodology (UVM)~\cite{uvm}, drives random traffic on both clocks and
compares what comes out with what went in. It covers only the traffic it ran.
Property checking goes further, with a solver that searches all inputs for a
violation of the assertions an engineer writes, and the author of this FIFO
ships such proofs. They cover runs of any length by
$k$-induction~\cite{kinduction}, for the RTL at one size.

Synthesis then replaces the RTL with gates. The testbench can be rerun on the
gates, slowly and for few tests, so the main check is an equivalence checker.
It pairs the registers of the two designs and compares the logic between them,
a method that scales to whole chips. Its verdict is about two circuits,
though, and says nothing of queues or words.

Added together, the two results seem to be enough, since the RTL keeps the
words in order and the gates match the RTL. But both analyses read a crossing
the way Verilog does, where a register on the read clock always sees the write
pointer as a clean value, either 7 or 8. The half-flipped pointer appears in
neither. Joining the two results therefore says nothing about the one event
that makes a FIFO hard to build. Crossings go to a separate tool that looks
for known shapes, such as two flip-flops in a row, and leaves the rest to
human review; some simulators also inject random old-or-new outcomes
there~\cite{cdcfx}, but only for the traffic they run.

What these tools lack, good as each is at its own question, is a common
language in which one result can be a premise for the next and a crossing
behaves as it does in silicon. \proj{} uses Lean as that language. Timing,
design-rule and layout-versus-schematic checks answer physical questions and
stay as they are.

\section{One compiler, three models}

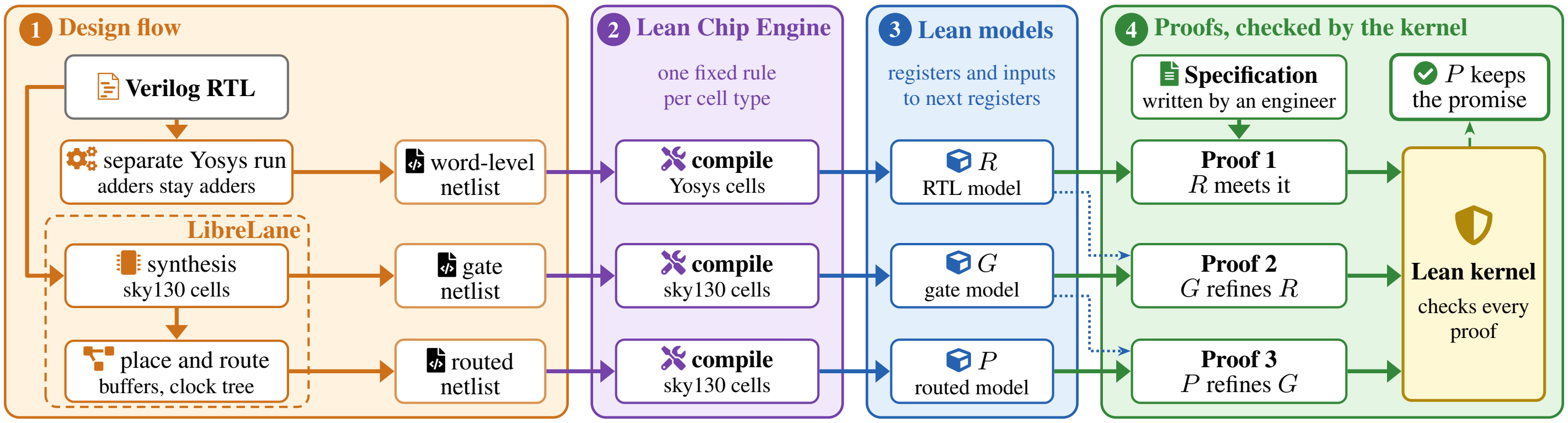
\begin{figure*}[t]
\centering
\resizebox{0.97\textwidth}{!}{\begin{tikzpicture}[axpic]
  \def\yt{4.08}\def\yr{3.03}\def\yg{1.80}\def\yp{0.69}
  \foreach \a/\b/\c in {0/6.95/axFlow, 7.25/10.35/axEng, 10.65/13.25/axMod, 13.55/19.25/axPrf}
    \draw[axpanel, \c D, fill=\c F] (\a,0) rectangle (\b,5.08);
  \foreach \x/\n/\c/\t in {0.38/1/axFlow/Design flow, 7.52/2/axEng/Lean Chip Engine, 11.0/3/axMod/Lean models, 13.92/4/axPrf/{Proofs, checked by the kernel}} {
    \node[axbadge, fill=\c D] at (\x,4.79) {\n};
    \node[font=\axb, text=\c D, anchor=west, inner sep=0pt] at (\x+0.27,4.79) {\t};}
  \draw[axFlowD, densely dashed, line width=0.8pt, rounded corners=4pt] (0.5,0.13) rectangle (3.75,2.49);
  \node[font=\axb, text=axFlowD, inner sep=0pt] at (2.95,2.32) {LibreLane};
  \begin{scope}[every node/.style={axcard, draw=axFlowD, font=\axn, minimum width=2.75cm, minimum height=0.78cm}]
    \node[draw=black!55] (v) at (2.12,\yt) {\axcode\ \textbf{Verilog RTL}};
    \node (y) at (2.12,\yr) {\textcolor{axFlowD}{\faCogs}\ separate Yosys run\\[-1pt]\axs adders stay adders};
    \node[minimum height=0.72cm] (n) at (2.12,\yg-0.05) {\textcolor{axFlowD}{\faMicrochip}\ synthesis\\[-1pt]\axs sky130 cells};
    \node[minimum height=0.72cm] (l) at (2.12,\yp-0.12) {\textcolor{axFlowD}{\faProjectDiagram}\ place and route\\[-1pt]\axs buffers, clock tree};
  \end{scope}
  \begin{scope}[every node/.style={axcard, draw=axFlowD!75, font=\axn, minimum width=1.85cm, minimum height=0.78cm}]
    \node (n1) at (5.75,\yr) {\faFileCode\ word-level\\[-1pt]netlist};
    \node (n2) at (5.75,\yg-0.05) {\faFileCode\ gate\\[-1pt]netlist};
    \node (n3) at (5.75,\yp-0.12) {\faFileCode\ routed\\[-1pt]netlist};
  \end{scope}
  \begin{scope}[axFlowD]
    \draw[axgo] (v) -- (y); \draw[axgo] (v.west) -- ++(-0.46,0) |- (n.west); \draw[axgo] (n) -- (l);
    \draw[axgo] (y) -- (n1); \draw[axgo] (n) -- (n2); \draw[axgo] (l) -- (n3);
  \end{scope}
  \node[axlab, text=axEngD] at (8.8,\yt) {one fixed rule\\per cell type};
  \begin{scope}[every node/.style={axcard, draw=axEngD, font=\axn, minimum width=2.5cm, minimum height=0.78cm}]
    \node (e1) at (8.8,\yr) {\textcolor{axEngD}{\faTools}\ \textbf{compile}\\[-1pt]\axs Yosys cells};
    \node (e2) at (8.8,\yg-0.05) {\textcolor{axEngD}{\faTools}\ \textbf{compile}\\[-1pt]\axs sky130 cells};
    \node (e3) at (8.8,\yp-0.12) {\textcolor{axEngD}{\faTools}\ \textbf{compile}\\[-1pt]\axs sky130 cells};
  \end{scope}
  \node[axlab, text=axModD] at (11.95,\yt) {registers and inputs\\to next registers};
  \begin{scope}[every node/.style={axcard, draw=axModD, font=\axn, minimum width=2.0cm, minimum height=0.78cm}]
    \node (R) at (11.95,\yr) {\textcolor{axModD}{\faCube}\ $R$\\[-1pt]\axs RTL model};
    \node (G) at (11.95,\yg-0.05) {\textcolor{axModD}{\faCube}\ $G$\\[-1pt]\axs gate model};
    \node (P) at (11.95,\yp-0.12) {\textcolor{axModD}{\faCube}\ $P$\\[-1pt]\axs routed model};
  \end{scope}
  \foreach \i/\m in {1/R,2/G,3/P} {\draw[axgo, axEngD] (n\i) -- (e\i); \draw[axgo, axModD] (e\i) -- (\m);}
  \begin{scope}[every node/.style={axcard, draw=axPrfD, font=\axn, minimum width=2.65cm, minimum height=0.78cm}]
    \node (S) at (15.25,\yt) {\textcolor{axPrfD}{\faIcon{file-alt}}\ \textbf{Specification}\\[-1pt]\axs written by an engineer};
    \node (p1) at (15.25,\yr) {\textbf{Proof 1}\\[-1pt]$R$ meets it};
    \node (p2) at (15.25,\yg-0.05) {\textbf{Proof 2}\\[-1pt]$G$ refines $R$};
    \node (p3) at (15.25,\yp-0.12) {\textbf{Proof 3}\\[-1pt]$P$ refines $G$};
  \end{scope}
  \draw[axgo, axPrfD] (S) -- (p1);
  \foreach \m/\q in {R/p1,G/p2,P/p3} \draw[axgo, axPrfD] (\m) -- (\q);
  \draw[-{Stealth[length=1.6mm]}, densely dotted, line width=0.9pt, axModD] ($(R.east)+(0,-0.25)$) -- (13.4,\yr-0.25) |- ($(p2.west)+(0,0.25)$);
  \draw[-{Stealth[length=1.6mm]}, densely dotted, line width=0.9pt, axModD] ($(G.east)+(0,-0.25)$) -- (13.4,\yg-0.30) |- ($(p3.west)+(0,0.25)$);
  \node[axbox, draw=axKerD, fill=axKerF, line width=1pt, minimum width=1.75cm, minimum height=3.12cm] (k) at (18.15,1.77)
    {{\fontsize{14}{14}\selectfont\textcolor{axKerD}{\faIcon{shield-alt}}}\\[4pt]\textbf{Lean kernel}\\[2pt]\axs checks every\\[-1pt]\axs proof};
  \foreach \q in {p1,p2,p3} \draw[axgo, axPrfD] (\q.east) -- (\q.east -| k.west);
  \node[axbox, draw=axPrfD, fill=white, line width=1.2pt, minimum width=1.95cm, minimum height=0.80cm] (E) at (18.1,\yt) {\axok\ $P$ keeps\\[-1pt]the promise};
  \draw[axPrfD, densely dashed, -{Stealth[length=1.7mm]}, line width=0.9pt] (k.north -| E) -- (E);
\end{tikzpicture}}
\caption{\proj{} beside the LibreLane flow. One compiler reads the design at
three points and writes the models $R$, $G$ and $P$. Three proofs link the
specification to $P$; dotted arrows bring in the model above. The dashed
arrow, to the promise, is an argument on paper.}
\label{fig:flow}
\end{figure*}

\proj{} runs beside LibreLane~\cite{librelane}, the open-source flow built on
Yosys~\cite{yosys} and OpenROAD, and reads the design at three points
(Fig.~\ref{fig:flow}). The first is the RTL. A Yosys run separate from
synthesis parses it into the word-level netlist behind the model $R$, in which
an adder is still a single adder and the FIFO's memory a single memory.
Synthesis maps the design to sky130, an open 130~nm standard-cell library, and
its gate netlist gives $G$. Place and route then adds buffers and a clock
tree. The routed netlist gives $P$.

At each point the compiler, called the \engine{}, writes the netlist as a Lean
function from the current registers and inputs to the next contents of the
registers. Lean can run this function like any other program. It can also
prove facts about it for all states and inputs at once.

A proof about a model is worth no more than the model. The compiler therefore
applies a fixed rule to each cell type, the same for all chips, and refuses
any cell it cannot translate exactly. Of the 93 cell types in the Yosys
simulation library, it has rules for 60, drops 9 that have no outputs and
refuses the other 24, latches and tri-state drivers among them. The rules for
379 of the 428 sky130 cells are generated from the library's Liberty file, the
cell descriptions that synthesis itself reads; the rest are refused or have no
outputs. Where Verilog leaves a result undefined, as in a division by zero,
the model takes a free input, whose value a proof may not assume.

Other recent Lean tools also translate RTL~\cite{rtl2lean,infiniverif}; in
\proj{} the translation is tested. Sampled inputs run through the reference
Verilog of each cell, and each answer becomes a small theorem stating that the
Lean rule gives the same answer. The kernel has checked 23,118 of these
comparisons without a failure. Each RTL model also ran in lockstep with a
simulation of its netlist and agreed with it.

\section{Modeling the clock crossing}

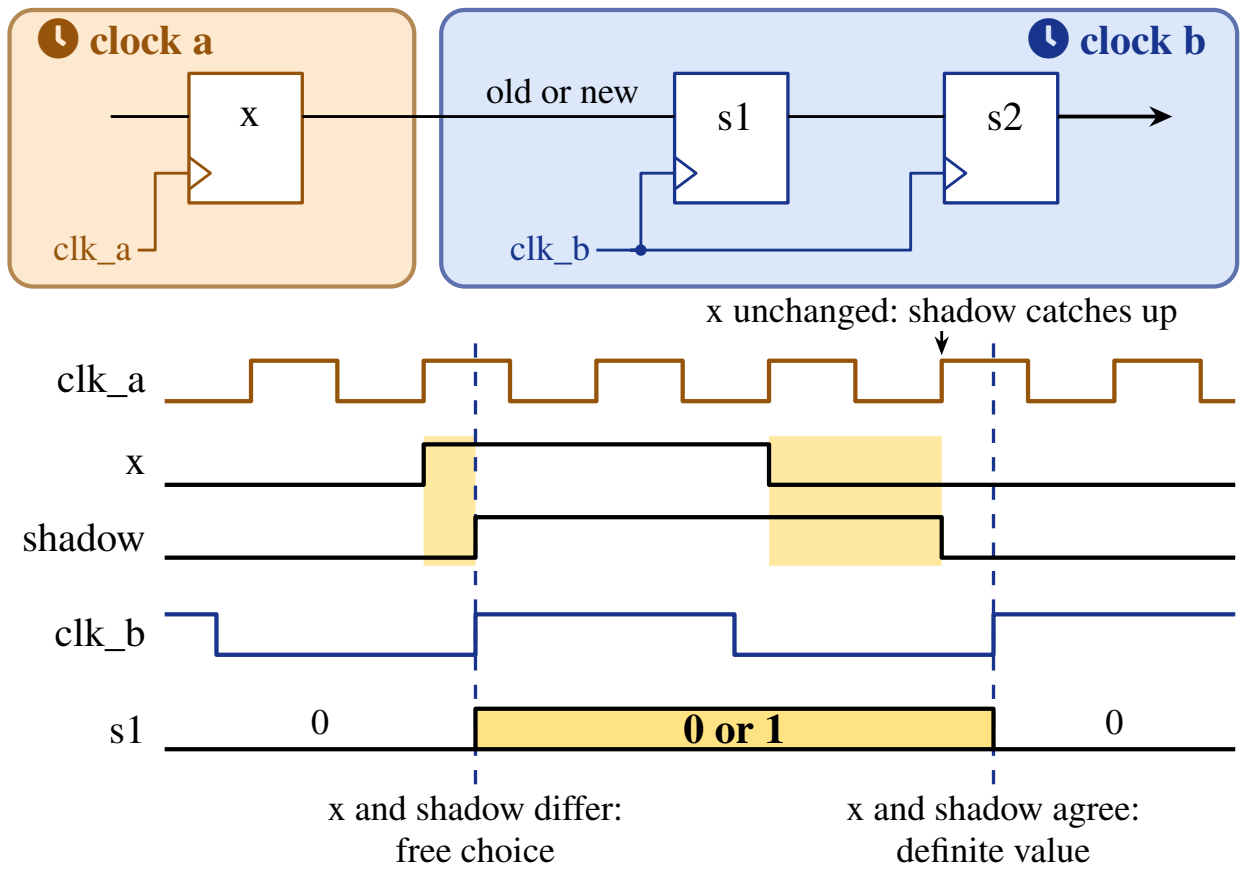
\begin{figure}[t]
\centering
\resizebox{0.87\columnwidth}{!}{\begin{tikzpicture}[axpic]
  \draw[axpanel, draw=axCaD!70, fill=axCaF] (0,4.35) rectangle (3.0,6.40);
  \draw[axpanel, draw=axCbD!70, fill=axCbF] (3.2,4.35) rectangle (9.1,6.40);
  \pic (a) at (1.75,5.45) {axff={x/axCaD/}};
  \pic (b) at (5.35,5.45) {axff={s1/axCbD/}};
  \pic (c) at (7.35,5.45) {axff={s2/axCbD/}};
  \draw (0.75,5.61) -- (a-d) (a-q) -- (b-d) (b-q) -- (c-d);
  \draw[axarr] (c-q) -- ++(0.85,0);
  \node[axlab, anchor=south] at (4.1,5.66) {old or new};
  \draw[axCaD] (a-c) -- ++(-0.25,0) |- (0.95,4.62); \node[axlab, anchor=east, text=axCaD] at (0.95,4.62) {clk\_a};
  \draw[axCbD] (b-c) -- ++(-0.25,0) |- (4.35,4.62) (c-c) -- ++(-0.25,0) |- (4.6,4.62);
  \fill[axCbD] (4.68,4.62) circle (1.2pt);
  \node[axlab, anchor=east, text=axCbD] at (4.35,4.62) {clk\_b};
  \node[font=\axb, text=axCaD, anchor=west] at (0.08,6.19) {\faClock\ clock a};
  \node[font=\axb, text=axCbD, anchor=east] at (9.0,6.19) {\faClock\ clock b};
  \begin{scope}[shift={(1.15,0)}, x=0.64cm]
    \def\h{0.30}
    \fill[axHotF!75] (3,2.28) rectangle (3.6,3.24) (7,2.28) rectangle (9,3.24);
    \draw[axCbD, dashed, line width=0.7pt] (3.6,0.66) -- (3.6,3.95) (9.6,0.66) -- (9.6,3.95);
    \foreach \t/\y in {clk\_a/3.5,x/2.88,shadow/2.34,clk\_b/1.62,s1/0.92}
      \node[axlab, font=\axn, anchor=east] at (-0.15,\y+0.15) {\t};
    \begin{scope}[line width=0.9pt]
      \draw[axCaD, shift={(0,3.5)}] (0,0) \foreach \t in {1,3,5,7,9,11} { -- (\t,0) -- (\t,\h) -- (\t+1,\h) -- (\t+1,0)} -- (12.4,0);
      \draw[shift={(0,2.88)}] (0,0) -- (3,0) -- (3,\h) -- (7,\h) -- (7,0) -- (12.4,0);
      \draw[shift={(0,2.34)}] (0,0) -- (3.6,0) -- (3.6,\h) -- (9,\h) -- (9,0) -- (12.4,0);
      \draw[axCbD, shift={(0,1.62)}] (0,\h) -- (0.6,\h) -- (0.6,0) -- (3.6,0) -- (3.6,\h) -- (6.6,\h) -- (6.6,0) -- (9.6,0) -- (9.6,\h) -- (12.4,\h);
      \draw[shift={(0,0.92)}] (0,0) -- (3.6,0) (9.6,0) -- (12.4,0);
      \draw[fill=axHotF] (3.6,0.92) rectangle (9.6,0.92+\h);
    \end{scope}
    \node[font=\axb] at (6.6,1.07) {0 or 1};
    \node[axlab] at (1.8,1.12) {0}; \node[axlab] at (11.0,1.12) {0};
    \node[axlab, anchor=north] at (3.6,0.62) {x and shadow differ:\\free choice};
    \node[axlab, anchor=north] at (9.6,0.62) {x and shadow agree:\\definite value};
    \draw[-{Stealth[length=1.4mm]}, line width=0.6pt] (9.0,4.02) -- (9.0,3.84);
    \node[axlab, anchor=south] at (9.0,3.98) {x unchanged: shadow catches up};
  \end{scope}
\end{tikzpicture}}
\caption{A bit \texttt{x} crosses from \texttt{clk\_a} to \texttt{clk\_b}.
The shadow keeps the old value of \texttt{x} until \texttt{clk\_b} reads it or
\texttt{clk\_a} rises again. When \texttt{clk\_b} rises while the two differ,
\texttt{s1} may take either one. \texttt{s1} and \texttt{s2} form the
synchronizer.}
\label{fig:cross}
\end{figure}

The FIFO has two clocks that drift past each other and two asynchronous
resets, so \proj{} treats each of the four as a separate event. One step of
the model is one toggle of one of them, a run is any sequence of steps, and a
theorem about all runs covers all the ways the clocks can interleave.

The harder case is a read edge that arrives while the write pointer is moving.
A flip-flop that samples a changing wire can settle to the old value or the
new one, independently of its neighbors, so the model keeps a \emph{shadow}
beside the register: the value the register held just before the last rising
edge of its own clock. The two become equal when the reading clock
fires, or when the register's own clock rises without changing it. A pointer
that is standing still thus reads as a plain number. If the reading clock
fires while the two differ, each captured bit takes the old value or the new
one as a free input decides (Fig.~\ref{fig:cross}).

Two registers that read the same bit may therefore disagree, and logic between
the clocks sees the mixture. Registers that an asynchronous reset can change
between two reads get shadows and choices too, and a proof has to hold for
every value of every choice. If they all pick the current value, what is left
is ordinary Verilog.

\begin{figure}[t]
\centering
\begin{minipage}{\dimexpr\columnwidth-6.8pt\relax}
\begin{lstlisting}[language=Lean, xleftmargin=0pt, xrightmargin=0pt, caption={The fact behind the pointer crossing, as Lean checks it. Here \texttt{\^{}\^{}\^{}} is XOR and \texttt{\&\&\&} is AND, both bit by bit. The last two lines are the proof.}, label={lst:gray}, captionpos=b]
def gray (q : BitVec 4) : BitVec 4 := q ^^^ (q >>> 1)

-- d marks the Gray bits that change when q counts up:
-- at least one (d ≠ 0), and no more than one.
theorem gray_one_bit (q : BitVec 4) :
    let d := gray (q + 1) ^^^ gray q
    d ≠ 0 ∧ d &&& (d - 1) = 0 := by
  simp only [gray]
  bv_decide
\end{lstlisting}
\end{minipage}
\end{figure}

Under this rule a binary pointer caught between 7 and 8 can read as any
number, so the FIFO sends its pointers in Gray code, an ordering in which
counting up changes a single bit~\cite{cummings}. The step from 7 to 8 becomes
0100 to 1100. Any mixture is one of those two. A reader that gets the old
pointer may see the FIFO as empty a little longer than it is, which delays a
word but does not lose it. Listing~\ref{lst:gray} is the one-bit fact in Lean.

The pointers also pass through a synchronizer, two flip-flops in a row on the
receiving clock. The data words cross without one, straight from the memory to
the read register, so Proof~1 has to show that each has settled before it is
read.

\section{Carrying the specification down}

An engineer writes the specification in Lean from the FIFO's documentation.
Proof~1 shows that $R$ meets it on all runs that use the FIFO as documented.
This proof is written for each design and rests on an invariant, a statement
that survives each step of a run; for the FIFO, it relates the registers to a
queue of words. Below the RTL, the remaining question is whether the gates
still do what the RTL did.

The relation that answers it is \emph{refinement}: every behavior of the lower
model is one the upper model allows. Equality would be too strict. The model
$R$ leaves undefined values open, and synthesis picks one for each. Refinement is
enough, because if nothing the RTL allows can lose a word, and the gates do
only what the RTL allows, the gates cannot lose one either. Proof~2 shows that
$G$ refines $R$, and Proof~3 that $P$ refines $G$, so the promise reaches $P$
the same way. All three proofs are Lean theorems. The argument that joins them
is made on paper.

\begin{figure}[t]
\centering
\resizebox{0.87\columnwidth}{!}{\begin{tikzpicture}[axpic]
  \def\w{0.72}\def\axkeep{axModD}
  \def\yr{3.70}\def\yg{1.60}
  \fill[axHotF!85] (2.77,\yr+0.36) -- (2.77,5.00) -- (7.80,5.00) -- (7.80,4.36) -- (7.98,4.36) -- (7.61,\yr+0.44) -- (7.24,4.36) -- (7.42,4.36) -- (7.42,4.56) -- (4.17,4.56) -- (4.17,\yr+0.36) -- cycle;
  \fill[axHotF!85] (2.77,\yg-0.40) -- (2.77,0.30) -- (7.80,0.30) -- (7.80,0.94) -- (7.98,0.94) -- (7.61,\yg-0.44) -- (7.24,0.94) -- (7.42,0.94) -- (7.42,0.74) -- (4.17,0.74) -- (4.17,\yg-0.40) -- cycle;
  \node[axlab] at (5.28,4.78) {logic in R that feeds this bit};
  \node[axlab] at (5.28,0.52) {gates in G that feed this bit};
  \fill[axPrfF, rounded corners=3pt] (7.25,\yg-0.42) rectangle (7.97,\yr+0.38);
  \foreach \xo/\vals in {1.31/{0/axModD/black/axPrfD,1/axModD/black/axPrfD,0/axModD/black/axPrfD,1/axModD/black/axPrfD},
                         5.81/{0/black!38/black!55/black!38,1/black!38/black!55/black!38,1/axModD/black/axPrfD,0/black!38/black!55/black!38}} {
    \foreach \v/\lc/\tc/\pc [count=\i from 0] in \vals {
      \pgfmathsetmacro\x{\xo+\w*(\i+0.5)}
      \colorlet{axfill}{white}\ifx\lc\axkeep\colorlet{axfill}{axModF}\fi
      \draw[\lc, fill=axfill] (\x-0.36,\yr-0.30) rectangle (\x+0.36,\yr+0.30);
      \draw[\lc, fill=white] (\x-0.26,\yg-0.33) rectangle (\x+0.26,\yg+0.33);
      \draw[\lc, line width=0.5pt] (\x-0.26,\yg-0.27) -- (\x-0.15,\yg-0.19) -- (\x-0.26,\yg-0.11);
      \node[font=\axb, text=\tc] at (\x,\yr) {\v}; \node[font=\axb, text=\tc] at (\x+0.02,\yg+0.07) {\v};
      \draw[\pc, line width=1pt] (\x,\yg+0.38) -- (\x,2.45) (\x,2.85) -- (\x,\yr-0.35);
      \node[font=\axb, text=\pc, inner sep=0pt] at (\x,2.65) {=};
    }}
  \draw[axModD, line width=1.1pt] (1.31,\yr-0.30) rectangle (4.19,\yr+0.30);
  \draw[black!38, line width=1.1pt] (5.81,\yr-0.30) rectangle (8.69,\yr+0.30);
  \draw[axModD, line width=0.8pt] (7.25,\yr-0.30) rectangle (7.97,\yr+0.30);
  \draw[axPrfD, line width=1.6pt, rounded corners=3pt] (7.25,\yg-0.42) rectangle (7.97,\yr+0.38);
  \node[axlab, anchor=west, align=left] at (0,\yr) {{\axb\textcolor{axModD}{R}}\\register\\word};
  \node[axlab, anchor=west, align=left] at (0,\yg) {{\axb\textcolor{axModD}{G}}\\flip-flops};
  \draw[axarr, line width=1.4pt] (4.42,2.65) -- (5.60,2.65);
  \node[axlab, anchor=south] at (4.99,2.75) {one clock\\event};
  \node[font=\axb] at (2.75,5.28) {Before: all bits agree};
  \node[font=\axb, text=axPrfD] at (7.1,5.28) {One cut: this bit still agrees};
\end{tikzpicture}}
\caption{One RTL word and the flip-flops that implement it, paired bit by
bit. All pairs in the design, not only the word shown, are assumed to agree
before the event. A cut asks whether one pair still agrees after it.}
\label{fig:cut}
\end{figure}
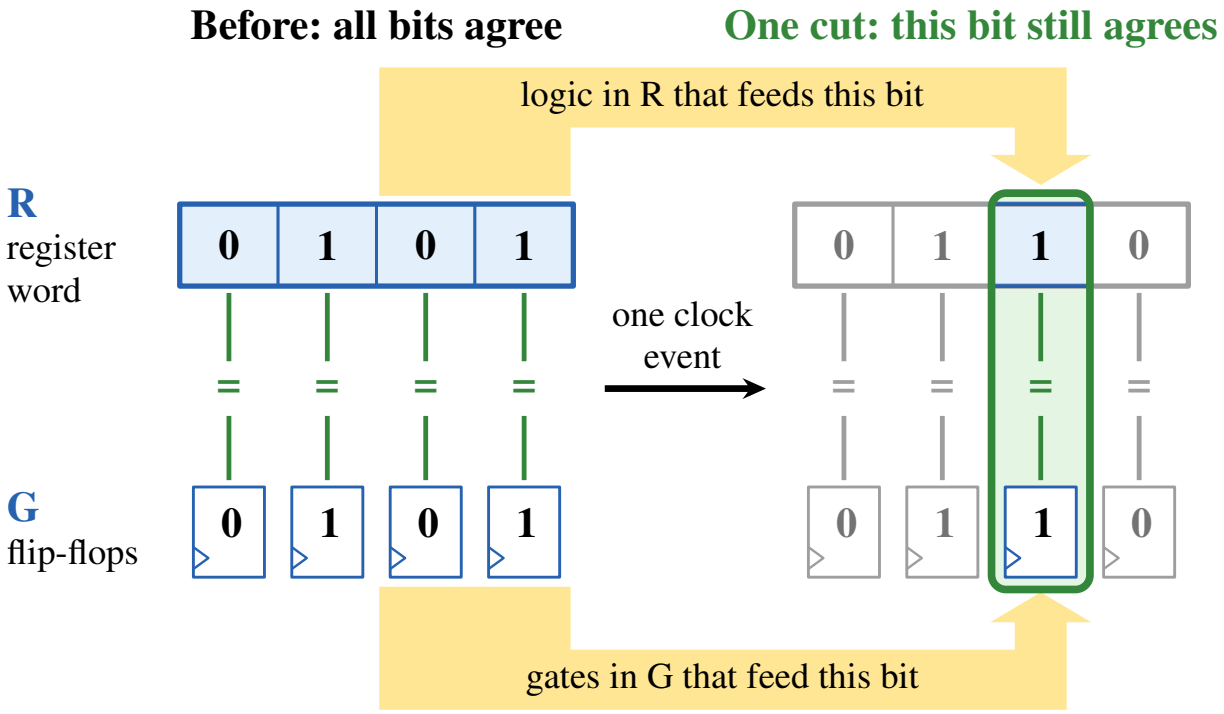

\begin{figure*}[t]
\centering
\resizebox{0.97\textwidth}{!}{\begin{tikzpicture}[axpic, y=0.88cm]
  \foreach \x/\i/\t/\s/\c in {0/{\faIcon{exchange-alt}}/{(a) FIFO}/two clocks/axEng, 6.5/{\faProjectDiagram}/{(b) AXI4-Lite crossbar}/size/axFlow, 13.0/{\faTh}/{(c) TPU}/arithmetic/axPrf} {
    \draw[axpanel, draw=\c D, fill=\c F] (\x,0) rectangle (\x+6.2,4.05);
    \node[font=\axb, text=\c D, anchor=base west, inner sep=0pt] at (\x+0.2,3.66) {\i\ \t};
    \node[axlab, anchor=base east, inner sep=0pt] at (\x+6.0,3.66) {chosen for \textbf{\s}};}
  \node[axbox, draw=axCaD, fill=axCaF, minimum width=1.2cm, minimum height=2.55cm] (w) at (0.85,1.8) {Write\\side};
  \node[axbox, draw=axCbD, fill=axCbF, minimum width=1.2cm, minimum height=2.55cm] (r) at (5.35,1.8) {Read\\side};
  \draw[fill=white] (2.2,2.15) rectangle (4.0,3.25);
  \foreach \i in {1,...,7} \draw[black!35, line width=0.4pt] (2.2,2.15+\i*0.1375) -- (4.0,2.15+\i*0.1375);
  \node[axlab, fill=white, inner sep=1.5pt] at (3.1,2.7) {8 words\\of 16 bits};
  \draw[axarr] (1.45,2.7) -- (2.2,2.7); \draw[axarr] (4.0,2.7) -- (4.75,2.7);
  \foreach \y/\c/\f in {1.62/axCbD/axCbF, 0.82/axCaD/axCaF}
    \foreach \x in {2.75,3.45} {
      \draw[\c, fill=\f] (\x-0.2,\y-0.24) rectangle (\x+0.2,\y+0.24);
      \draw[\c, line width=0.5pt] (\x-0.2,\y-0.17) -- (\x-0.1,\y-0.10) -- (\x-0.2,\y-0.03);}
  \draw[axarr] (1.45,1.62) -- (2.55,1.62); \draw (2.95,1.62) -- (3.25,1.62); \draw[axarr] (3.65,1.62) -- (4.75,1.62);
  \draw[axarr] (4.75,0.82) -- (3.65,0.82); \draw (3.25,0.82) -- (2.95,0.82); \draw[axarr] (2.55,0.82) -- (1.45,0.82);
  \node[axlab] at (3.1,0.36) {two-flop synchronizers};
  \begin{scope}[shift={(6.72,0)}]
    \foreach \j in {1,...,8} \draw[axNeuD, line width=0.7pt] (1.35+\j*0.5,0.72) -- (1.35+\j*0.5,3.25);
    \foreach \i in {1,...,4} {
      \draw[axNeuD, line width=0.7pt] (1.35,0.62+\i*0.55) -- (5.6,0.62+\i*0.55);
      \draw[fill=white, rounded corners=1pt] (1.05,0.62+\i*0.55-0.17) rectangle (1.4,0.62+\i*0.55+0.17);
      \foreach \j in {1,...,8} \fill (1.35+\j*0.5,0.62+\i*0.55) circle (1.5pt);}
    \foreach \j in {1,...,8} \draw[fill=white] (1.35+\j*0.5-0.17,0.58) rectangle (1.35+\j*0.5+0.17,0.90);
    \node[axlab] at (0.45,1.99) {4\\masters};
    \node[axlab] at (3.6,0.36) {8 slaves};
  \end{scope}
  \begin{scope}[shift={(13.0,0)}]
    \foreach \x in {2.3,4.2} \foreach \y in {2.45,1.1}
      \node[axbox, draw=axModD, fill=axModF, minimum width=1.15cm, minimum height=0.68cm] at (\x,\y) {MAC};
    \foreach \y in {2.45,1.1} {\draw[axarr] (1.1,\y) -- (1.725,\y); \draw[axarr] (2.875,\y) -- (3.625,\y); \draw[axarr] (4.775,\y) -- (5.4,\y);}
    \foreach \x in {2.3,4.2} {\draw[axarr] (\x,3.35) -- (\x,2.85); \draw[axarr] (\x,2.05) -- (\x,1.5);}
    \node[axlab] at (3.25,0.36) {$2\times2$ array, signed 8-bit multiply and add};
  \end{scope}
\end{tikzpicture}}
\caption{The three designs and what each one tests.}
\label{fig:chips}
\end{figure*}
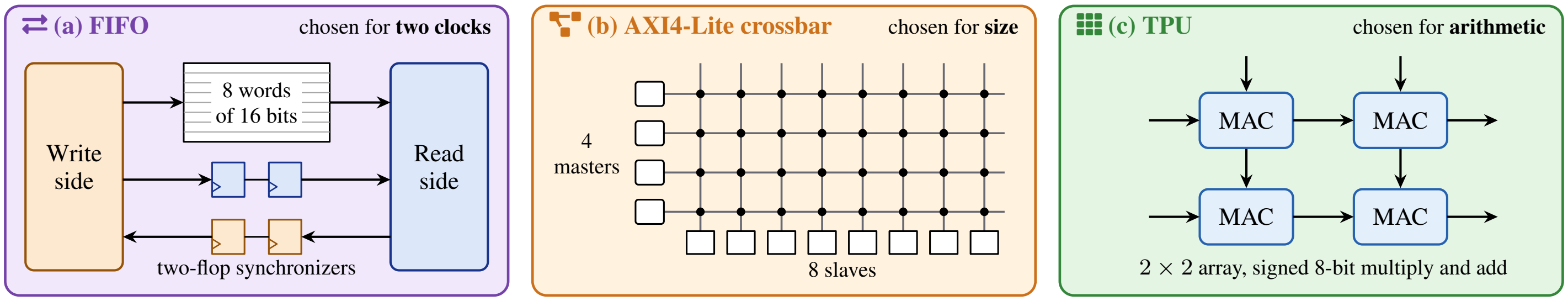

A generator writes Proofs~2 and~3. As in translation validation~\cite{pnueli},
they check the result of each synthesis or routing run, not the tools. The
generator first pairs registers: the write pointer is one four-bit word in $R$
and four flip-flops in $G$, each of which gets one bit of the word as its
partner (Fig.~\ref{fig:cut}). Candidate pairs come from names and from the
values both models take on the same random inputs, which is safe because a
wrong pair only makes the proof fail. Synthesis is run without moving logic across registers, since each
one needs a partner; place and route keeps the names of flip-flops, so Proof~3
pairs them by name.

The proof then splits into small questions called \emph{cuts}. A cut takes one
pair and one event and asks: if all pairs agree before the event, does this
one agree after it? The upper model's free inputs, undefined values and
old-or-new choices alike, are set to whatever the lower model chose. What is
left depends only on the logic feeding that register, which stays small on a
large chip, and a SAT solver settles it from inside Lean. Outputs get cuts
too. A single theorem, proved once for all designs, joins the cuts by
induction: pairs that agree at the start still agree after a run of any
length.

Neither the generator nor the solver has to be trusted: the kernel checks the
finished proof, and the solver returns a certificate~\cite{lrat} that Lean
replays. That replay runs as compiled code for speed, which adds the Lean
compiler to what must be trusted. The assumptions Lean lists for these proofs
are its standard axioms and this replay.

\section{Three chips}

\begin{table}[t]
\centering\footnotesize
\caption{Results for the three chips at their default parameters.}
\label{tab:results}
\renewcommand{\arraystretch}{1.08}
\begin{tabular}{@{}lrrr@{}}
\toprule
 & FIFO & Crossbar & TPU \\
\midrule
Events (clocks and async resets) & 4 & 1 & 1 \\
Cells in $R$ & 34 & 4,116 & 168 \\
Cells in $G$ & 474 & 10,698 & 2,396 \\
Cells in $P$ & 719 & 17,091 & 2,713 \\
Flip-flops in $G$ & 175 & 2,244 & 180 \\
\midrule
Properties, Proof 1 & 12 & 3 & 3 \\
Cuts, Proof 2 & 1,567 & 2,264 & 184 \\
Cuts, Proof 3 & 1,543 & 2,264 & 184 \\
\midrule
Time, Proof 1 (min) & 2 & $<$1 & $<$1 \\
Time, Proof 2 (min) & 46 & 17 & 5 \\
Time, Proof 3 (min) & 5 & 14 & 3 \\
\bottomrule
\end{tabular}
\end{table}

The FIFO tests the crossing rule. Two other open-source designs test size and
arithmetic (Fig.~\ref{fig:chips}). The crossbar, from the same collection,
connects four masters to eight slaves over the AXI4-Lite bus. The TPU (tensor
processing unit)~\cite{tttpu} is a $2\times2$ systolic array that multiplies
matrices of signed bytes. All three proofs hold for all three designs, on a
laptop with 16~GB of memory (Table~\ref{tab:results}).

The FIFO's specification has twelve properties. The central one says that
words come out in the order they went in, with none lost, repeated or
invented. The others cover capacity, flags and reset: a full FIFO accepts
nothing, an empty one delivers nothing, and a flag may clear a few edges late
but never early. All twelve hold from any start state once the FIFO has been
reset, under four documented assumptions. In short, both resets are asserted
together and held long enough, with no request meanwhile.

Proof~2 holds from any gate state for the crossbar and the TPU, because each
RTL bit has exactly one partner in the gates. For the FIFO, a register whose
asynchronous reset is active must also hold its reset value, as it does in
silicon; the generator finds and proves these reset facts itself, a search
counted in the FIFO's 46 minutes.

The crossbar has 2,244 flip-flops to the FIFO's 175, yet only 2,264 cuts to
its 1,567, because the FIFO has four events to check instead of one and
shadows to pair as well. The crossbar's three properties are basic. Its VALID
outputs, which announce data on a channel, go low at the first clock edge that
sees the reset. A falling clock edge changes no output. An idle channel shows
zeros on its address, data and response lines, so it leaks no other
port's data.

The TPU has few registers but arithmetic that is hard for a solver. Its main
property says that after a reset and eight back-to-back loads, with the
optional modes off, the output bytes are those of the matrix product, each
entry taken modulo $2^{16}$. The hardest cuts compare the RTL's single
multiply operator with the gates that synthesis built for it.

\section{Limits}

Yosys reads the Verilog for both $R$ and $G$. If it misread a construct, both
models could carry the same mistake, which only Proof~1 could expose, since
its specification comes from the documentation. The compiler is tested but not
proved. A specification can be incomplete: nothing in the crossbar's three
properties says that a request reaches the right slave. Each netlist is one
parameter setting, so a deeper FIFO needs new proofs.

The crossing rule describes which values a flip-flop may capture but not how
long it takes to settle. A synchronizer with one flip-flop looks the same to
it as one with two; the case for the second rests on a
mean-time-between-failures estimate. The rule also assumes that only the most
recent change can still be in flight, so the wires of a crossing, pointer or
data, must differ in delay by less than half a period of the faster clock.
Timing analysis has to check that, as it checks the release of a reset close
to a clock edge.

\section{Conclusion}

In \proj{}, three Lean proofs and a short argument on paper take a line of
documentation to the routed gates, with the clock crossing modeled as
old-or-new bits all the way down. The engineer supplies the specification and
Proof~1; the compiler and the generator supply the rest. The longer aim is
functional sign-off by proof, with no UVM testbench to write. That takes
specifications as complete as a good test plan, and larger designs. Security
comes after. A proof that a secret never affects an output an attacker can see
compares two runs, and carrying it down to the gates takes a stronger relation
than refinement.

\end{document}